\documentclass[a4paper, 10pt, twocolumn]{article}
\usepackage[british]{babel}
\usepackage{microtype}
\usepackage{amsmath,amsfonts,amsthm}
\usepackage[svgnames,table]{xcolor}
\definecolor{GammaDarkGreen}{rgb}{0.113,0.278,0.2745}
\definecolor{GammaCharcoal}{rgb}{0.0706, 0.0706, 0.0706}
\definecolor{GammaRed}{HTML}{B71325}
\definecolor{GammaGreen}{HTML}{004846}
\usepackage{booktabs}
\usepackage{lastpage}
\usepackage{graphicx}
\usepackage{enumitem}
\setlist{leftmargin=*,itemsep=0.4ex,parsep=0ex,topsep=0.8ex,partopsep=0ex}
\setlist[itemize]{label=\color{GammaRed}$\triangleright$}
\usepackage{sectsty}
\chapterfont{\normalfont\Large\color{GammaRed}}
\sectionfont{\normalfont\Large\color{GammaRed}}
\subsectionfont{\normalfont\large\color{GammaCharcoal}}
\subsubsectionfont{\normalfont\normalsize\color{GammaGreen}}

\usepackage{subfig}

\usepackage{caption}
\DeclareCaptionLabelFormat{abbrevfig}{\color{GammaRed}Fig.\ #2}
\DeclareCaptionLabelFormat{abbrevtab}{\color{GammaRed}Tab.\ #2}
\usepackage[pdftex]{hyperref}
\pdftrailerid{}
\hypersetup{colorlinks=true,linkcolor=GammaDarkGreen,citecolor=GammaDarkGreen,filecolor=GammaDarkGreen,urlcolor=GammaDarkGreen}

\addto\extrasenglish{%
}

\usepackage{geometry}
\usepackage[utf8]{inputenc}
\usepackage[T1]{fontenc}
\IfFileExists{nimbusmononarrow.sty}{\usepackage{nimbusmononarrow}}{}
\usepackage{tgheros}
\usepackage{sansmath}
\usepackage{fancyhdr}
\usepackage{titling}

\newcommand{\authorstyle}[1]{{\large\color{GammaCharcoal}#1}}
\newcommand{\institution}[1]{{\footnotesize\itshape\color{GammaDarkGreen}#1\/}}
\newcommand{\onbehalf}[1]{{\large\color{GammaCharcoal}#1}}

\pretitle{%
    \noindent
    \begin{minipage}[t]{0.63\textwidth}\vspace{20pt}
        \LARGE\color{GammaRed}
}

\posttitle{%
    \end{minipage}%
    \hfill
    \begin{minipage}[t]{0.33\textwidth}\vspace{-50pt}
        \raggedleft
        \includegraphics[width=\linewidth]{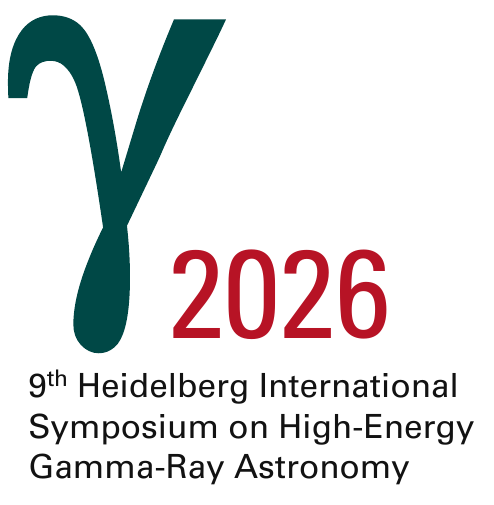}
    \end{minipage}%
}

\preauthor{\color{GammaDarkGreen}}
\postauthor{}
\predate{\begin{flushleft}\large\color{GammaRed}}
\postdate{\par\end{flushleft}}

\usepackage{lettrine}
\usepackage{xstring}
\newcommand{\initial}[1]{\lettrine[lines=2,findent=4pt,nindent=0pt]{\color{GammaRed}\emph{#1}}{}}
\newcommand{\lettrineabstract}[1]{\StrLeft{#1}{1}[\firstletter]\initial{\firstletter}\emph{{\StrGobbleLeft{#1}{1}}}}

\usepackage[backend=bibtex,style=numeric-comp,sorting=none,giveninits=true,citestyle=numeric]{biblatex}
\usepackage[autostyle=true]{csquotes}

\title{
    Gamma-ray astrophysics from space
}

\author{
	\authorstyle{G.~Principe\textcolor{GammaDarkGreen}{\textsuperscript{1,2,3}} \onbehalf{on behalf of the \textit{Fermi}-LAT Collaboration}}
	\newline\newline
    {\footnotesize
        \textsuperscript{\color{GammaDarkGreen}1}\institution{Dipartimento di Fisica, Universit\`a di Trieste, I-34127 Trieste, Italy}\\
        \textsuperscript{\color{GammaDarkGreen}2}\institution{Istituto Nazionale di Fisica Nucleare, Sezione di Trieste, I-34127 Trieste, Italy}\\
        \textsuperscript{\color{GammaDarkGreen}3}\institution{INAF -- Istituto di Radioastronomia, I-40129 Bologna, Italy}
    }\\
}

\date{\today}
\newcommand{\website}{\href{https://plan.events.mpg.de/event/543/}{Proceedings of the 9th Heidelberg Gamma-Ray Symposium}}

\newcommand{\Fermi}{\textit{Fermi}}
\newcommand{\FermiLAT}{\textit{Fermi}-LAT}

\begin{document}
\sansmath\maketitle
\thispagestyle{fancy}

\lettrineabstract{Space-based gamma-ray observatories provide continuous all-sky coverage from a few hundred keV to hundreds of GeV, bridging the gap between hard X-ray and very-high-energy gamma-rays observed by ground-based Cherenkov telescopes. Instruments such as Swift-BAT, INTEGRAL, Fermi-GBM, and Fermi-LAT have revolutionized our understanding of the high-energy Universe, enabling precision studies of non-thermal processes in astrophysical sources, cosmological probes through measurements of the extragalactic background light and large-scale structure correlations, and major discoveries in time-domain astrophysics through transient phenomena.
In this proceeding, I review key achievements and recent advances in space-based gamma-ray astrophysics, highlighting their impact on astrophysics, cosmology, and multi-messenger science, also in view of future missions designed to close the long-standing MeV sensitivity gap.}

%==============================================================================
\section{Introduction}
\label{sec:intro}
%==============================================================================

Gamma rays carry direct information on the most energetic processes in the Universe: particle acceleration in relativistic jets and shocks, the interaction of cosmic rays with interstellar gas and radiation, nuclear decay lines, and the extreme environments of compact objects. Because the Earth's atmosphere absorbs gamma rays, their study at MeV and GeV energies is only possible from balloons or from space. Ground-based Cherenkov and air-shower arrays reach the very-high-energy (VHE, $E>100$~GeV) domain indirectly, through the showers that gamma rays produce in the atmosphere.

The aim of this contribution is threefold: to \emph{know our past}, by briefly retracing the history of space-based gamma-ray missions (Sect.~\ref{sec:history}); to \emph{understand the present}, through an overview of the \Fermi\ mission (Sect.~\ref{sec:fermi}) and of selected recent results in time-domain astrophysics (Sect.~\ref{sec:transients}); and to help \emph{build the future}, by collecting a few lessons learnt (Sect.~\ref{sec:lessons}). The view presented here is necessarily personal and incomplete.

%==============================================================================
\section{A brief history of space-based gamma-ray astronomy}
\label{sec:history}
%==============================================================================

\begin{figure*}
    \centering
    \includegraphics[width=0.95\textwidth]{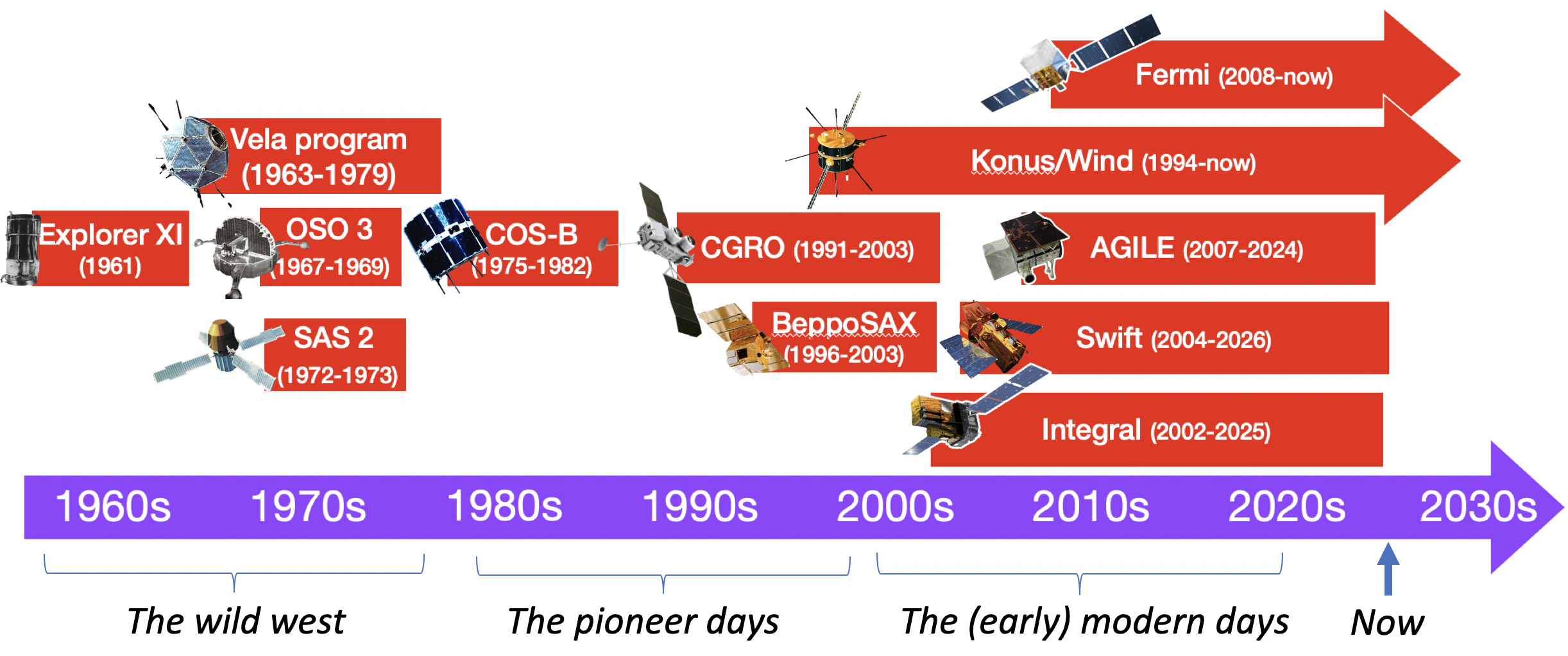}
    \caption{Timeline of the main space-based gamma-ray missions, from Explorer~XI (1961) to the currently operating \Fermi\ (2008--now) and Konus-Wind (1994--now).}
    \label{fig:timeline}
\end{figure*}

\begin{figure*}
    \centering
    \includegraphics[width=1.6\columnwidth]{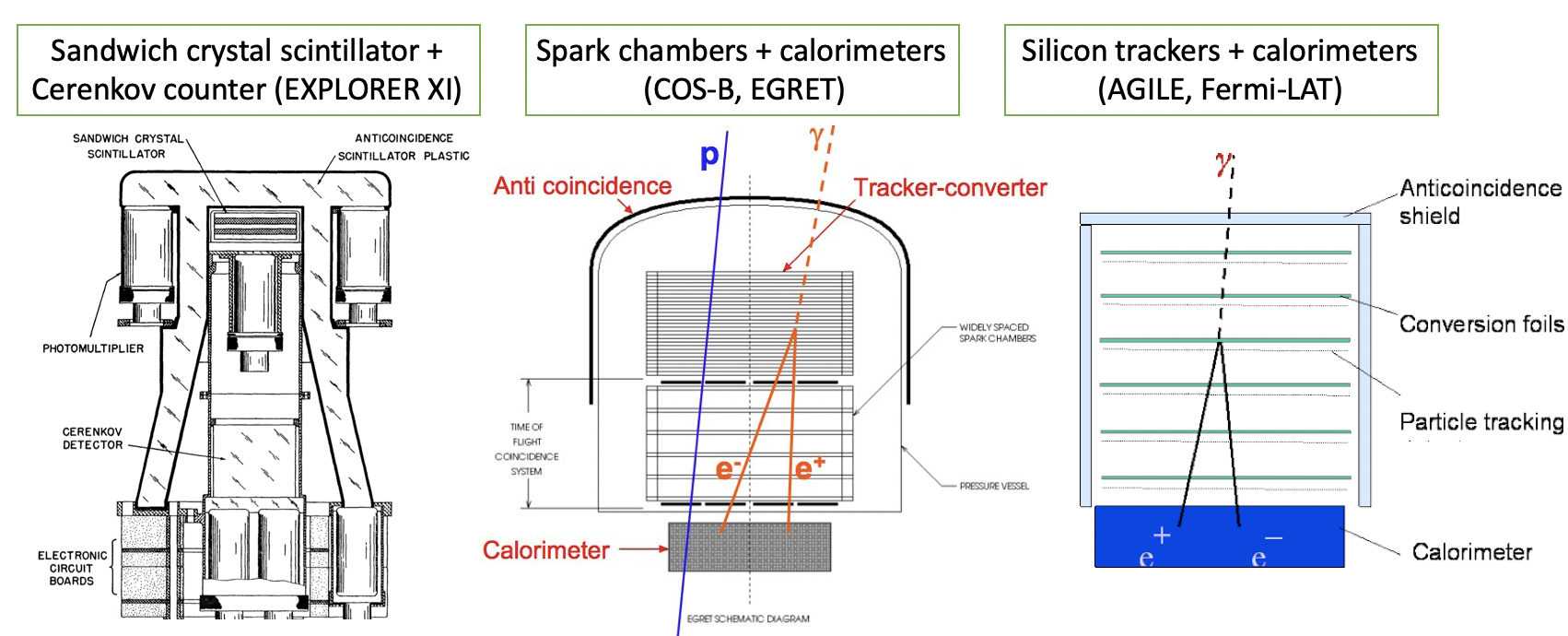}
    \caption{Evolution of the detection techniques for space-based gamma-ray telescopes: sandwich-crystal scintillator plus Cherenkov counter (Explorer~XI); spark chamber plus calorimeter (COS-B, EGRET); silicon tracker plus calorimeter (AGILE, \FermiLAT). In the last two cases the incoming gamma ray converts into an electron--positron pair, whose tracks are used to reconstruct its direction.}
    \label{fig:techniques}
\end{figure*}

The history of the field can be roughly divided into three periods (Fig.~\ref{fig:timeline}), which also mark the evolution of the detection technique: from scintillator and Cherenkov counters, to spark chambers coupled to calorimeters, to modern silicon-strip trackers coupled to calorimeters (Fig.~\ref{fig:techniques}).

\subsection{The ``wild west'' (1960s and 1970s)}
\label{sec:wildwest}

The first detection of cosmic gamma rays was obtained by the Explorer~XI satellite, which operated between May and September 1961 and recorded 22 events above 50~MeV, consistent with a cosmic origin~\cite{Kraushaar1965}. A few years later, gamma rays were seen from space for reasons that had nothing to do with astronomy. The Vela satellites (1963--1979) were designed to monitor compliance with the nuclear test-ban treaty. On 2 July 1967, Vela~3 and Vela~4 recorded a flash of gamma rays that did not match the signature of a nuclear explosion. This was the first gamma-ray burst (GRB), although the discovery was published only in 1973~\cite{Klebesadel1973}. With no localisation capability, the Vela detectors could only establish that the bursts came from outside the Solar System.

The Orbiting Solar Observatory OSO-3 (1967--1969) produced the first gamma-ray map of the sky above 50~MeV, establishing that a steady cosmic gamma-ray emission exists beyond that of solar flares, and that it is concentrated along the Galactic plane~\cite{Kraushaar1972}. The Small Astronomy Satellite SAS-2 (1972--1973) confirmed the diffuse emission above 35~MeV, showed that it follows the large-scale structure of the Galaxy, and detected the first individual sources, among them the Crab and Vela pulsars~\cite{Fichtel1975}.

\subsection{The pioneer days (1975 to the 1990s)}
\label{sec:pioneer}

With the European COS-B mission (1975--1982), equipped with a spark chamber sensitive from 50~MeV to 5~GeV, gamma-ray astronomy moved from the \emph{detection} of gamma rays to the \emph{imaging} of the high-energy sky. Its second catalog reported 25 sources~\cite{Swanenburg1981}.

The real breakthrough came with the Compton Gamma-Ray Observatory (CGRO, 1991--2000), one of NASA's Great Observatories~\cite{Gehrels1993}. Its four instruments covered almost six decades in energy, from $\sim$30~keV to $\sim$30~GeV, and revealed a dynamic and highly energetic gamma-ray sky. The BATSE all-sky monitor recorded 2704 GRBs, whose isotropic distribution pointed to a cosmological origin. OSSE provided spectroscopy at 0.05--10~MeV. COMPTEL produced the first catalog in the 0.75--30~MeV band, with 32 steady sources and 31 GRBs~\cite{Schonfelder2000}. EGRET (20~MeV--30~GeV) detected 271 steady sources, 170 of them unidentified~\cite{Hartman1999}. It established blazars as a new class of gamma-ray emitters, mapped the Galactic diffuse emission, confirmed an isotropic extragalactic background, and observed GeV emission from pulsars and GRBs~\cite{Thompson2008}. In the same period, the Italian--Dutch BeppoSAX satellite (1996--2002) localised GRBs precisely enough to discover their X-ray afterglows~\cite{Costa1997}, while Konus-Wind, launched in 1994, is still monitoring GRBs today.

\subsection{The (early) modern era (2000s and 2010s)}
\label{sec:modern}

The ESA INTEGRAL observatory (2002--2025) covered the 3~keV--10~MeV band with coded-mask imaging, a field of view up to $9^\circ\times9^\circ$ and an angular resolution down to $\sim$1~arcmin~\cite{Winkler2003}. Over more than two decades it discovered more than 600 new hard-X-ray sources~\cite{Kuulkers2021}, and it mapped the 511~keV positron-annihilation line, whose emission was found to be distributed asymmetrically in the inner Galaxy rather than following the distribution of star formation~\cite{Weidenspointner2008}. INTEGRAL also showed how important a mission can be for science it was not designed for. 
%It detected the short GRB in coincidence with the gravitational-wave event GW170817~\cite{Savchenko2017}, found new classes of transients such as supergiant fast X-ray transients, recorded the hard X-ray burst associated with the FRB-like radio emission of the Galactic magnetar SGR~1935+2154~\cite{Mereghetti2020}, and serendipitously caught a $\sim$0.1~s giant flare from a magnetar in M82~\cite{Mereghetti2024}. %INTEGRAL ended its science operations in February 2025, and all its data are available through the INTEGRAL Science Legacy Archive.

The Neil Gehrels Swift Observatory (2004--2026) combined a wide-field hard X-ray monitor (BAT, 15--150~keV) with narrow-field X-ray (XRT, 0.3--10~keV) and UV/optical (UVOT, 170--600~nm) telescopes~\cite{Gehrels2004}. Its built-in multi-wavelength design and rapid autonomous slewing made it the reference facility for transients and targets of opportunity. Swift detected about 1800 GRBs, roughly 100 per year, localised to arcsecond precision. %After a commercial attempt to raise its decaying orbit was called off in August 2026, Swift ended science operations in October 2026 and re-entered the atmosphere in November 2026.

The Italian AGILE mission (2007--2024) combined a gamma-ray imager (30~MeV--50~GeV) with a hard X-ray monitor (18--60~keV) and a mini-calorimeter (0.35--50~MeV)~\cite{Tavani2009}. AGILE discovered flux variability in the Crab Nebula~\cite{Tavani2011}, and its mini-calorimeter turned a gamma-ray astronomy mission into a powerful tool for atmospheric physics. AGILE recorded thousands of terrestrial gamma-ray flashes (TGFs) associated with thunderstorms~\cite{Maiorana2020}; see~\cite{Vercellone2024} for a review of its results.

%==============================================================================
\section{The \Fermi\ Gamma-ray Space Telescope}
\label{sec:fermi}
%==============================================================================

The \Fermi\ Gamma-ray Space Telescope was launched on 11 June 2008. Its main instrument, the Large Area Telescope (LAT), is a pair-conversion telescope made of a silicon-strip tracker, a CsI(Tl) calorimeter and an anti-coincidence shield~\cite{Atwood2009}. It covers the energy range from 20~MeV to more than 300~GeV and observes more than 20\% of the sky at any instant, surveying the entire sky every $\sim$3~hours. The Gamma-ray Burst Monitor (GBM) observes the whole unocculted sky and detects transients between 8~keV and 40~MeV~\cite{Meegan2009}. After about 100\,000 orbits, the LAT keeps working with a remarkable $\sim$99\% uptime for science~\cite{Ajello2021}. It has processed more than a trillion on-board triggers, and more than 2~billion photons are publicly available at the \Fermi\ Science Support Center (FSSC).

\subsection{The gamma-ray sky seen by the LAT}
\label{sec:catalogs}

The LAT has revealed a rich population of Galactic and extragalactic gamma-ray emitters. The latest general catalog, 4FGL-DR4, contains 7194 sources detected in 14 years of data~\cite{Abdollahi2022,Ballet2023}. Because 4FGL-DR4 was built incrementally from the 8-year catalog, the source positions had not been fully updated. An early 16-year source list (FL16Y), a first step toward the 5FGL catalog, has now been released~\cite{Ballet2026}. It contains 7220 sources, 71\% of which are associated with a counterpart. Dedicated catalogs at the edges of the LAT energy range are also being updated. These include a second catalog of sources below 100~MeV (2FLE, 14 years, $\sim$450 sources),~\cite{2FLE2026} following the 198 sources of 1FLE~\cite{Principe2018}, and new high-energy catalogs 4FHL~\cite{4FHL2026} and 5FHL (in preparation).

The large LAT data set is also an ideal test bench for machine-learning techniques. An example, presented at this symposium, is the first \Fermi\-LAT Deep Learning all-sky source list (1FDL), whose performance is comparable to the standard likelihood analysis ~\cite{Bhattacharyya2026}.

\subsection{A transient factory}
\label{sec:pipelines}

\begin{figure}
    \centering
    \includegraphics[width=\columnwidth]{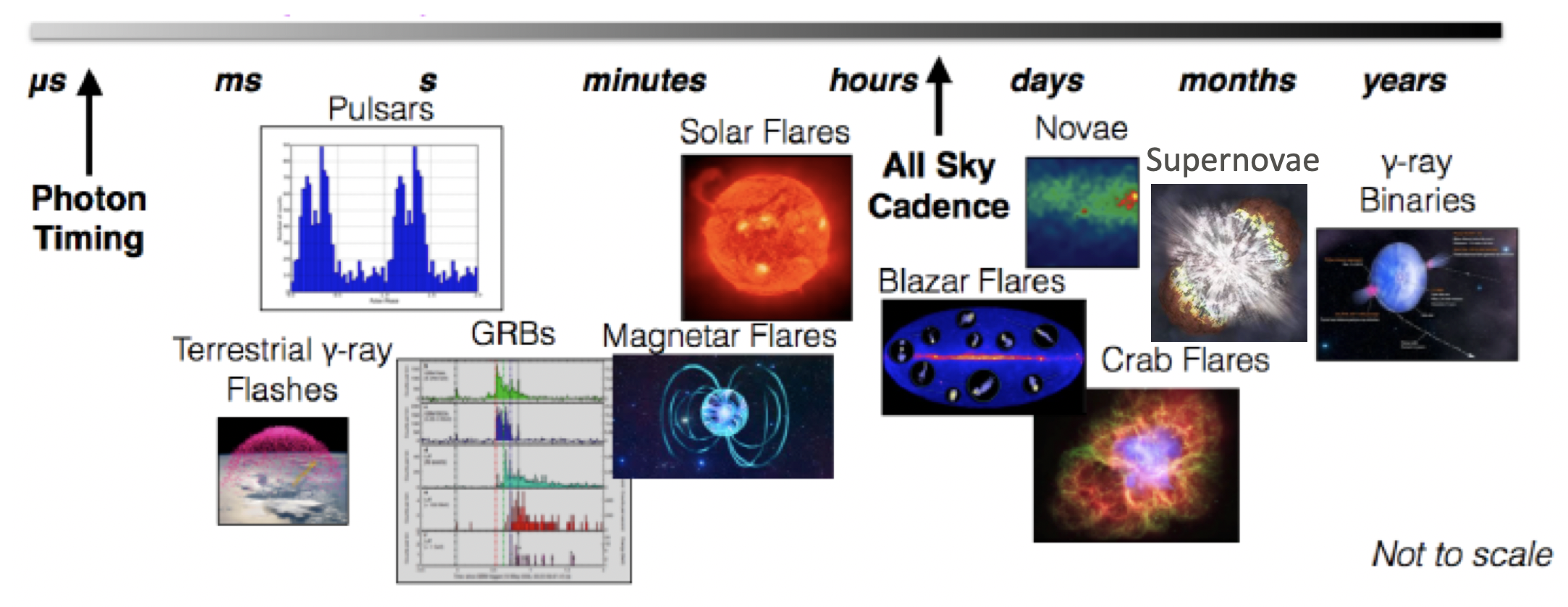}
    \caption{Variability time scales of the gamma-ray transients and periodic sources observed by \Fermi, from the microsecond precision of photon timing to the years-long modulation of gamma-ray binaries (not to scale).}
    \label{fig:timescales}
\end{figure}

Thanks to its all-sky cadence, \Fermi\ is a powerful machine for transient discovery. Its data are scanned by complementary pipelines tuned to different time scales; to name a few, the \Fermi\ All-sky Variability Analysis (FAVA) searches the whole sky for weekly flares~\cite{Abdollahi2017}, the LAT Light Curve Repository provides 3-day to 1-month light curves of all variable sources~\cite{Abdollahi2023}, and the GBM untriggered search finds millisecond-to-second events. The variability phenomena accessible to \Fermi\ thus span more than ten orders of magnitude in time (Fig.~\ref{fig:timescales}), from the millisecond pulsations of pulsars and the short spikes of TGFs to the year-long modulation of gamma-ray binaries. In the following section I select a few recent results, moving from the longer to the shorter time scales.

%==============================================================================
\section{The time-domain gamma-ray sky: from longer to shorter}
\label{sec:transients}
%==============================================================================

\subsection{Supernovae}
\label{sec:sne}

Core-collapse supernovae (CCSNe) may accelerate cosmic rays (CRs) during the earliest stages of their expansion, contributing to the Galactic CR population. The nearby Type~II SN~2023ixf in M101 offered an ideal test case: no gamma-ray emission was detected by the LAT and, under reasonable assumptions on the circumstellar medium, the non-detection constrains the fraction of the explosion energy transferred to CRs in the first days to be as low as $\sim$1\%, compared with the $\sim$10\% usually assumed for the Galactic CR budget~\cite{MartiDevesa2024}.

Superluminous supernovae (SLSNe) are 10--100 times brighter than normal CCSNe. What powers their extreme brightness is still debated, with two main scenarios: interaction of the ejecta with a dense circumstellar medium, or energy injection by a central engine such as a newborn millisecond magnetar. A systematic LAT search of six of the closest SLSNe found significant ($>5\sigma$) emission from SN~2017egm~\cite{Acero2026}, confirming an earlier indication~\cite{Li2024}. Results are consistent with the predictions of magnetar models, which makes this the first gamma-ray detection of an SLSN and points to a central engine playing a key role~\cite{Acero2026}.

\begin{figure}
    \centering
    \includegraphics[width=\columnwidth]{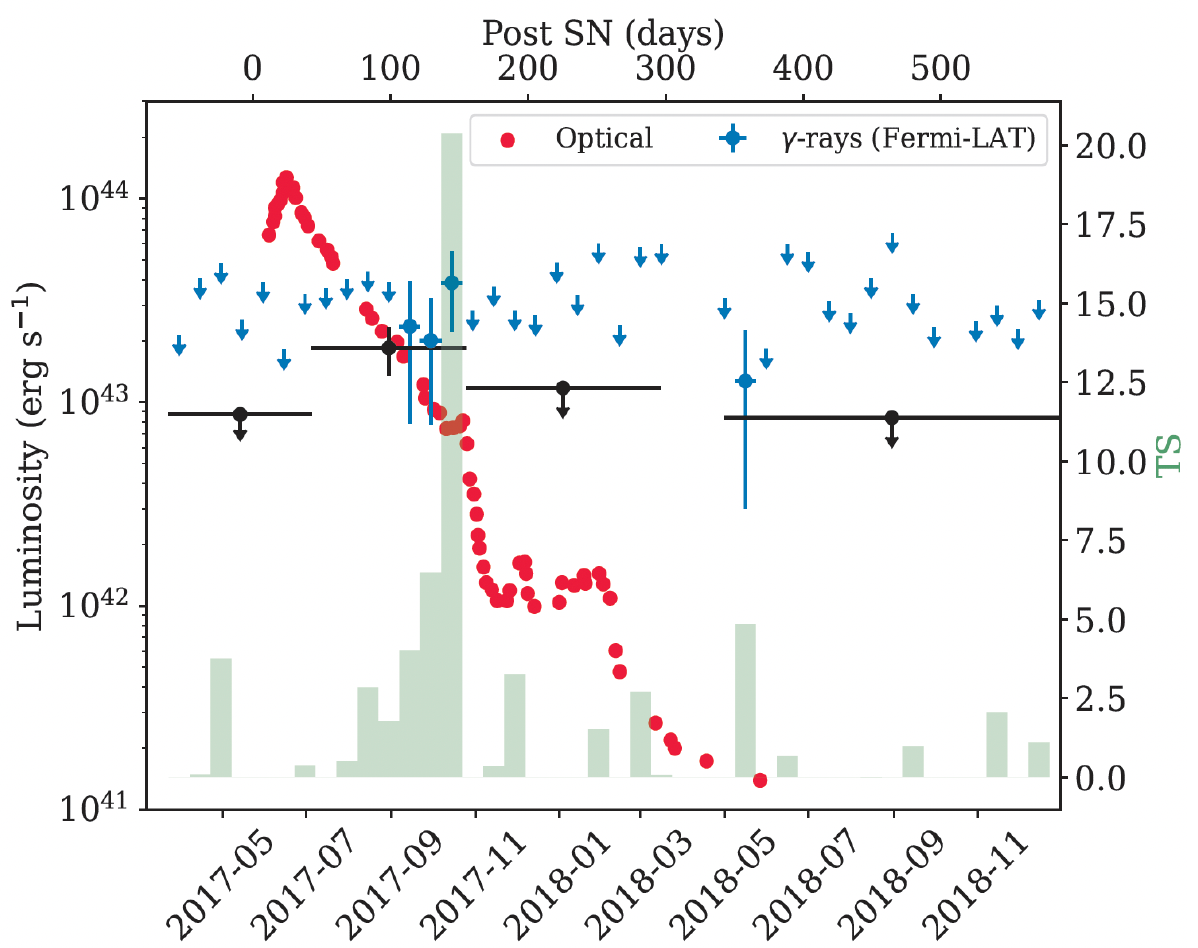}
    \caption{Optical (red) and \FermiLAT\ (blue) light curves of the superluminous supernova SN~2017egm. Green bars show the test statistic (TS) of the gamma-ray signal on 15-day intervals (right axis), and black symbols the six-month LAT upper limits. Adapted from~\cite{Acero2026}.}
    \label{fig:slsn}
\end{figure}

\subsection{Active galactic nuclei and the neutrino connection}
\label{sec:agn}

Blazars and jetted AGN constitute the most numerous class of extragalactic gamma-ray emitters~\cite{4FGL2020,4LAC2020}, presenting high-energy emission across a wide range of evolutionary stages and spatial scales, from compact sub-parsec regions~\cite{Migliori2016,Principe2020,Principe2021} to more extended kiloparsec-scale structures~\cite{CenALobes2010}. Their emission is variable on all time scales, from minutes to years.

High-resolution imaging combined with simultaneous multi-wavelength (MWL) monitoring is a powerful way to locate the gamma-ray emission zone. The Event Horizon Telescope (EHT) MWL campaigns on the radio galaxy M87 and 3C\,279 blazar are a remarkable example. In 2017, M87 was in a historically low state, and the modeling of the broadband spectrum excluded the event horizon as the site of gamma-ray emission~\cite{Algaba2021}. In 2018, a short VHE flare was detected, the first from M87 since 2010. Its origin is still unclear, but the observed variability time scale implies a VHE emitting region of size $R_\mathrm{VHE}\sim2\,R_\mathrm{EHT}$~\cite{Algaba2024}. A similar campaign was carried out on the blazar 3C~279 during the 2017 EHT observations~\cite{Principe2026}. The source showed a gamma-ray flaring episodes, toghether with a record UV--optical outburst. Two presented scenarios can explain the flaring activity: turbulent plasma cells in the jet crossing a standing shock, or the ejection of a new superluminal jet component (knot) around the time of the flares~\cite{Principe2026}.

The association of the high-energy neutrino IceCube-170922A with a gamma-ray flare of the blazar TXS~0506+056~\cite{IceCube2018} sparked a broad effort to identify further counterparts. The later neutrino excess from the Seyfert/starburst galaxy NGC~1068 is associated with faint, non-variable gamma-ray emission~\cite{IceCube2022}, which suggests that the neutrinos are produced in regions opaque to gamma rays. Systematic LAT follow-up of real-time neutrino searches have not yet identified other unambiguous counterparts~\cite{Garrappa2024}.

\subsection{Gamma-ray bursts and magnetars}
\label{sec:grbs}

The second LAT GRB catalog reports 186 GRBs detected in the first ten years of the mission~\cite{Ajello2019}. Two events stand out. GRB~170817A, detected by GBM about 1.7~s after the merger of two neutron stars (GW170817), was the first joint detection of electromagnetic and gravitational-wave (GW) signals~\cite{Abbott2017}. 
GRB~221009A, the ``brightest of all time'' (BOAT), is the burst with the highest flux ever observed by GBM~\cite{Lesage2023}. In the LAT it set several records~\cite{Axelsson2025}. It remained detectable by LAT for about two days. A 400~GeV photon arrived 33~ks after the GBM trigger, an energy that is hard to explain with synchrotron self-Compton (SSC) emission or TeV electromagnetic cascades ~\cite{Axelsson2025}. 

The LAT also detected, for the first time, GeV emission from a magnetar giant flare, which occurred in the nearby Sculptor galaxy (NGC~253)~\cite{Ajello2021Magnetar}. This result, together with the proposed link between magnetars and fast radio bursts (FRBs), motivated the largest and deepest systematic search to date for gamma-ray counterparts of FRBs, which found no significant emission~\cite{Principe2023FRB}.

\subsection{Pulsars and the gamma-ray pulsar timing array}
\label{sec:pulsars}

Before \Fermi, fewer than a dozen gamma-ray pulsars were known. The latest LAT pulsar catalog (3PC) contains 294 gamma-ray pulsars, about 10\% of the more than 3000 currently known pulsars~\cite{Smith2023}. They form a numerous and varied population, including young pulsars (both radio-loud and radio-quiet) and millisecond pulsars (MSPs), many of them in binary systems such as the ``spider'' black widows and redbacks.

\begin{figure}
    \centering
    \includegraphics[width=\columnwidth]{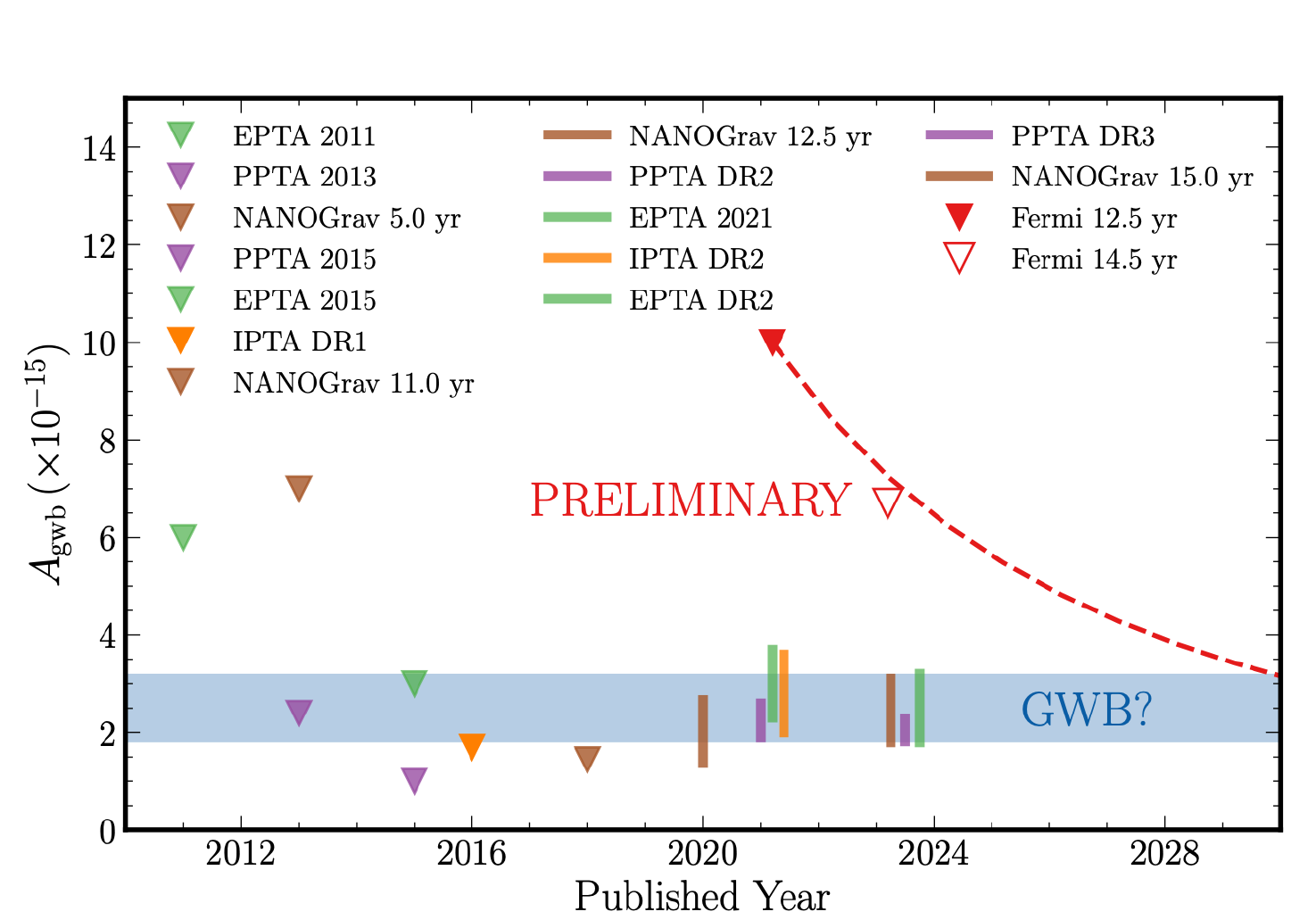}
    \caption{Constraints on the amplitude of the nanohertz gravitational-wave background from radio PTAs and from the \FermiLAT\ gamma-ray PTA (red), as a function of publication year. The dashed line shows the expected improvement of the LAT limit with time; the open triangle is a preliminary 14.5-year result. Updated from~\cite{Ajello2022}.}
    \label{fig:pta}
\end{figure}

The timing stability of millisecond pulsars (MSPs) allows for searches of nanohertz GWs, connected to  supermassive black hole binaries. Using 12.5 years of LAT data for 35 bright gamma-ray pulsars, the first gamma-ray PTA set a 95\% upper limit of $1.0\times10^{-14}$ on the GWB characteristic strain~\cite{Ajello2022}. Because the sensitivity improves steeply with the observing time span, a gamma-ray PTA could probe the amplitude suggested by radio PTAs observations~\cite{Agazie2023} within the next decade (Fig.~\ref{fig:pta}).

%==============================================================================
\section{Lessons learnt}
\label{sec:lessons}
%==============================================================================

Looking back at the missions discussed above, three properties seem to have been essential for their long-term scientific return:
\begin{itemize}[label=\color{GammaRed}\Large\textbullet]
    \item \textbf{Flexibility.} Instruments with good timing and fast response enable the study of short transients and pulsars. 
    \item \textbf{Adaptability.} Instruments can be repurposed for unexpected science, as the Vela satellites showed with GRBs, AGILE with TGFs, and \FermiLAT\ with GWs searches.
    \item \textbf{Accessibility.} Open-access public archives, public and standardised analysis software, and rapid public alerts have made gamma-ray data a resource for the whole community and enabled the follow-up observations on which multi-messenger astronomy relies.
\end{itemize}

After decades of gamma-ray surveys, the discovery of new transient phenomena with current telescopes remains particularly exciting. 

\section*{Acknowledgements}
The \FermiLAT\ Collaboration acknowledges support for LAT development, operation and data analysis from NASA and DOE (United States), CEA/Irfu and IN2P3/CNRS (France), ASI and INFN (Italy), MEXT, KEK and JAXA (Japan), and the K.A.~Wallenberg Foundation, the Swedish Research Council and the National Space Board (Sweden). Science analysis support in the operations phase from INAF (Italy) and CNES (France) is also gratefully acknowledged. This work was performed in part under DOE Contract DE-AC02-76SF00515. G.P acknowledges ISCRA for awarding this project access to the LEONARDO supercomputer, owned by the EuroHPC Joint Undertaking, hosted by CINECA (Italy).

\printbibliography[title={References}]

\end{document}